\documentclass[journal=jacsat,manuscript=article]{achemso}
\usepackage[version=3]{mhchem} 
\usepackage{graphicx}
\usepackage{xcolor}

\author{Wenting Meng}
\affiliation{Department of Chemistry and Chemical Biology, Institute for Quantitative Biomedicine, Rutgers University, Piscataway, NJ 08854, United States}
\altaffiliation{Current address: VelaVigo, Shanghai 200120, P. R. China}
\author{Shuo Li}
\affiliation{Department of Chemistry and Chemical Biology, Institute for Quantitative Biomedicine, Rutgers University, Piscataway, NJ 08854, United States}
\author{Katherine E. Helme}
\affiliation{School of Chemical and Biomolecular Sciences, Southern Illinois University Carbondale, Carbondale, IL 62901, United States}
\author{David A. Price}
\affiliation{School of Chemical and Biomolecular Sciences, Southern Illinois University Carbondale, Carbondale, IL 62901, United States}
\altaffiliation{Current address: Department of Medicine, Washington University School of Medicine, St. Louis, MO 63110, United States}
\author{Sean D. Moran}
\affiliation{School of Chemical and Biomolecular Sciences, Southern Illinois University Carbondale, Carbondale, IL 62901, United States}
\email{smoran@siu.edu}
\author{Lu Wang}
\email{lwang@chem.rutgers.edu}
\affiliation{Department of Chemistry and Chemical Biology, Institute for Quantitative Biomedicine, Rutgers University, Piscataway, NJ 08854, United States}

\title{Hydrogen Bond Distortions and Vibrational Delocalization in Model G-Quadruplexes}

\begin{document}

\begin{abstract}
G-quadruplexes are non-canonical nucleic acid structures formed by guanine-rich sequences and play important roles in genome regulation. In this work, we combine molecular dynamics (MD) simulations with theoretical and experimental linear and two-dimensional infrared (2D IR) spectroscopy to investigate (dG)$_n$ oligonucleotides that assemble into G-quadruplexes containing three to five stacked guanine quartets (G3-G5). MD simulations reveal pronounced layer-dependent structural heterogeneity. The outer quartets adopt relatively symmetric conformations stabilized by Hoogsteen hydrogen bonding, whereas interior quartets exhibit distorted geometries and weakened hydrogen bond networks. These structural variations modulate the guanine C=O stretching vibrations, giving rise to distinct features in the linear and 2D IR spectra within the 1600-1800 cm$^{-1}$ region. Analysis of the vibrational Hamiltonian uncovers mode delocalization spanning multiple G-quartets, while layer-specific $^{13}$C/$^{15}$N isotope labeling in G5 perturbs inter-quartet couplings and produces characteristic spectral changes. This integrated computational and experimental approach establishes a direct link between structural and electrostatic heterogeneity, vibrational delocalization, and IR spectral response of G-quadruplexes, providing molecular-level insight into the origins of their spectroscopic signatures.
\end{abstract}

\maketitle

\section{Introduction}

\begin{figure}
	\centering
	\includegraphics[width=0.55\textwidth]{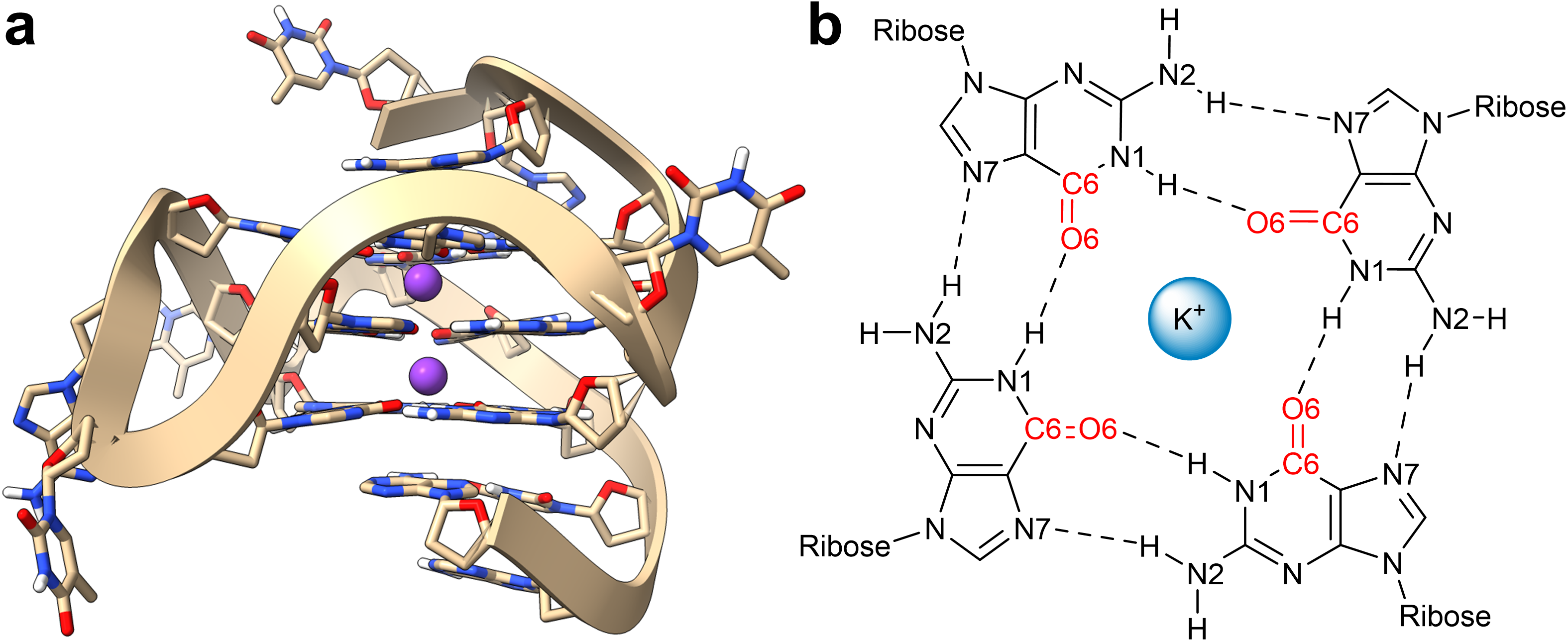}
	\caption{(a) Representative G-quadruplex structure formed in the human c-MYC promoter region (PDB ID 1XAV).\cite{Ambrus2005} Tan, red, blue, purple and white represent C, O, N, K and H atoms, respectively. (b) Chemical structure of a G-quartet with a centrally coordinated \ce{K+} ion. Hoogsteen hydrogen bonds are shown as dashed lines, and carbonyl chromophores are highlighted in red.}
	\label{fig:intro}
\end{figure}

The biological functions of DNA are intrinsically connected to its three-dimensional architecture, which undergoes constant fluctuations in the cellular environment. While the canonical B-form double helix is the most prevalent conformation, DNA can adopt a variety of alternative secondary structures under physiological conditions. Among them, G-quadruplexes have garnered considerable attention due to their unique structural properties and involvement in key biological processes.\cite{Smith1992,Rezler2003,Burge2006,Huppert2008,Qin2008,Moye2015,Kaushik2016,Spiegel2020,Varshney2020,DellOca2024} As demonstrated in Figure \ref{fig:intro}, G-quadruplexes are formed by guanine-rich sequences that assemble into stacked G-quartets, planar structures composed of four guanine bases linked by Hoogsteen hydrogen bonds. Multiple G-quartets organize through $\pi-\pi$ stacking interactions to produce the G-quadruplex scaffold, which is further stabilized by metal cations such as \ce{K+} and \ce{Na+} that coordinate within the central channel.\cite{Smith1992,Rezler2003,Burge2006,Huppert2008,Qin2008,Moye2015,Kaushik2016,Spiegel2020,Varshney2020,DellOca2024}

G-quadruplex motifs are enriched in telomeric and gene promoter regions, where they play important roles in telomere maintenance, replication initiation, and transcriptional regulation.\cite{Smith1992,Rezler2003,Burge2006,Huppert2008,Qin2008,Moye2015,Kaushik2016,Spiegel2020,Varshney2020,DellOca2024} These structures form through intra- and intermolecular folding pathways and exhibit pronounced topological diversity, including parallel, antiparallel and hybrid strand orientations, variations in loop length and sequence composition, and differences in the {\it syn/anti} glycosidic conformation of guanine residues.\cite{Spiegel2020,Varshney2020,DellOca2024,Jurkowski2025} This conformational polymorphism underpins their functional versatility and has motivated their exploration as therapeutic targets.\cite{Spiegel2020,Varshney2020,DellOca2024} Structural insight has been obtained from high-resolution techniques such as X-ray crystallography and nuclear magnetic resonance spectroscopy, which resolve G-quadruplex structures and ligand interactions at atomic resolution.\cite{Ambrus2005,Campbell2007,Adrian2012,Criscuolo2022,Chen2026} Spectroscopic approaches further provide thermodynamic and kinetic information: circular dichroism spectroscopy distinguishes their strand orientation and overall topology, while UV absorption and fluorescence measurements enable quantification of G-quadruplex stability and thermal melting.\cite{Mergny1998,Lane2008,Randazzo2013,Vummidi2013,VillarGuerra2018,DellOca2024}

Linear and two-dimensional infrared (2D IR) spectroscopy are powerful and complementary techniques for probing the structure, conformational dynamics and intermolecular interactions of G-quadruplexes.\cite{Mondragon2004,Guzman2006,Peng2014,Price2020,Price2022,Soenarjo2023} These experiments often target the 1600--1800 cm$^{-1}$ spectral region, which is dominated by guanine C=O stretching vibrations, as these modes are highly sensitive to base pairing, base stacking and the three-dimensional organization of nucleic acids.\cite{Taillandier1992,Banyay2003,Peng2011} To minimize spectral interference from the water bending mode ($\sim$1650 cm$^{-1}$), measurements are typically performed in \ce{D2O} rather than \ce{H2O}. For example, IR spectroscopy has been used to monitor the formation and stability of intramolecular G-quadruplexes, including the thrombin-binding DNA aptamer, under a range of mono- and divalent metal cation conditions.\cite{Mondragon2004,Guzman2006,Peng2014} More recently, advances in linear and 2D IR spectroscopy have enabled characterization of local structural disorder, identification of parallel and antiparallel strand topologies, quantification of vibrational coupling, and direct observation of folding and assembly processes in G-quadruplexes.\cite{Peng2014,Price2020,Price2022,Soenarjo2023} Despite these advances, interpretation of experimental spectra remains challenging due to significant spectral congestion: multiple C=O chromophores absorb within the same frequency window, and strong inter-chromophore coupling gives rise to collective and spatially delocalized vibrational excitations. As a result, overlapping signals in the 1600--1800 cm$^{-1}$ range complicate the direct assignment of spectral features to specific structural motifs and dynamic processes in G-quadruplexes. 

We have recently developed a theoretical framework that accurately and efficiently models the IR spectra of nucleic acids in the 1600-1800 cm$^{-1}$ region.\cite{Jiang2019,Jiang2020} By integrating vibrational frequency maps and transition charge coupling (TCC) models within a mixed quantum/classical approach, we have predicted the IR spectra of DNA duplexes and transfer RNA directly from molecular dynamics (MD) simulations and demonstrated good agreement with experimental measurements.\cite{Meng2023,Qian2024} In this work, we apply this computational framework to G-quadruplexes formed by four strands of (dG)$_n$ oligonucleotides and calculate their linear and 2D IR spectra in \ce{D2O}. By systematically varying the oligonucleotide length ($n=3-5$), we examine G-quadruplexes containing three to five stacked G-quartets (G3-G5) and quantify how structural variations influence vibrational frequencies, couplings and spectral line shapes of guanine C=O stretching vibrations. We further investigate how layer-specific $^{13}$C/$^{15}$N isotope labeling perturbs these vibrational modes and their spectroscopic features. The theoretical predictions are validated through comparison with experimental linear and 2D IR measurements of G-quadruplexes assembled from d(TG$_n$T) oligonucleotides, in which terminal thymine residues suppress strand aggregation and promote the formation of uniform G-quadruplex structures. Using this integrated computational and experimental approach, we elucidate how layer-dependent structural heterogeneity and hydrogen bonding interactions govern the IR spectral signatures of G-quadruplexes. 

\section{Results and Discussion}

\subsection{Structural Characteristics of G-Quadruplexes}

\begin{figure}
	\centering
	\includegraphics[width=0.55\textwidth]{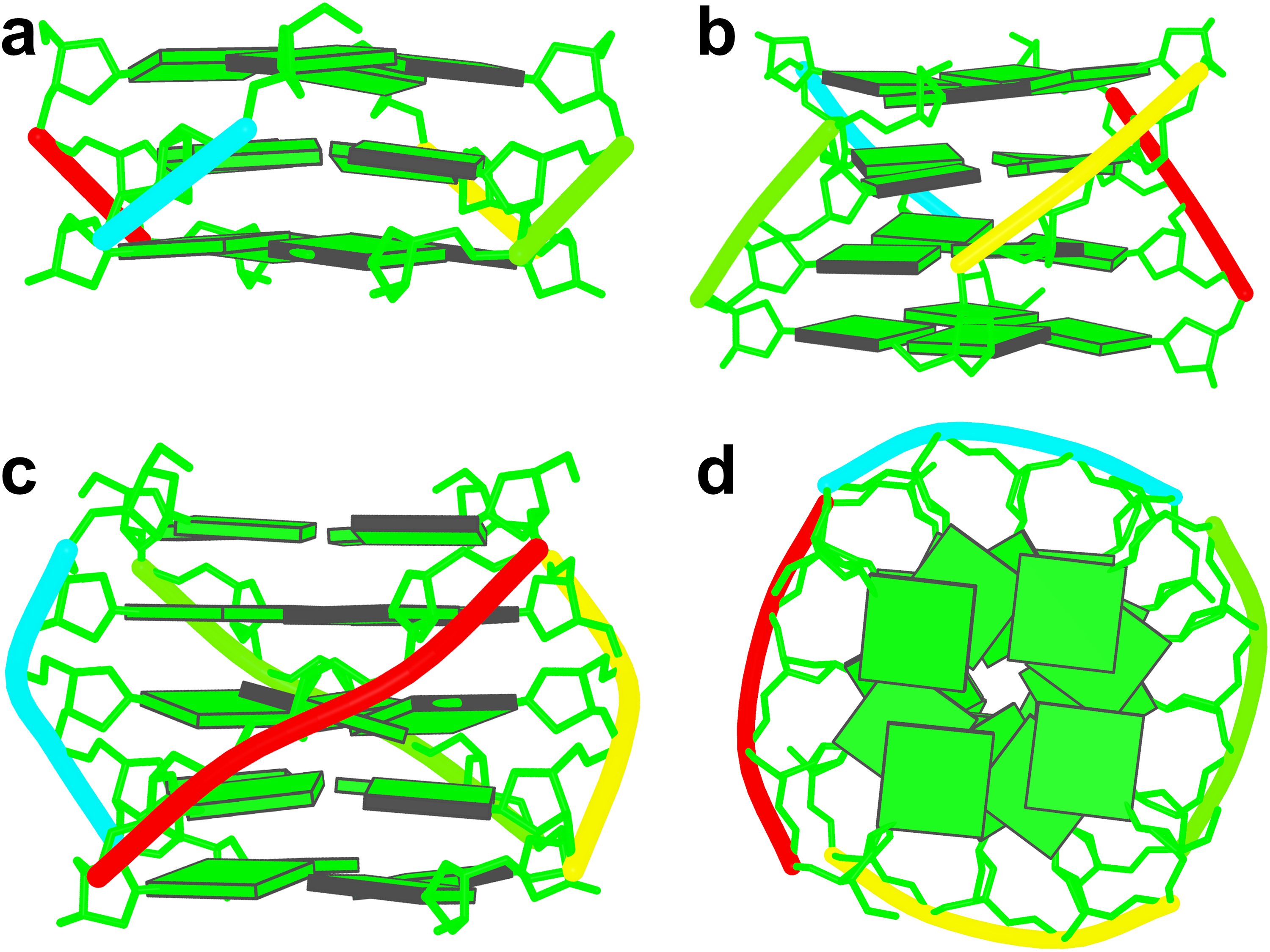}
	\caption{Representative structures of (a) G3, (b) G4, and (c, d) G5. Panels (c) and (d) depict the side and top views of G5, respectively. Guanine residues are represented as green rectangular blocks and the four strands are colored individually. \ce{K+} ions in the central channel are omitted for clarity. Structures were rendered using the Web 3DNA 2.0 server.\cite{Lu2003,Lu2008,Li2019}}
	\label{fig:structure}
\end{figure}

We have carried out MD simulations of G3, G4 and G5 in aqueous solution and observed that all three systems maintain stable G-quadruplex architectures. During the 2-ns production runs, the root-mean-square deviation (RMSD) of the heavy atoms ranges from 0.8 to 2.1 \AA~(Figure S1), indicating minimal backbone rearrangements and overall conformational integrity. As shown in Figure \ref{fig:structure}, G3, G4 and G5 comprise 3, 4 and 5 stacked G-quartets, respectively, each formed by four guanine residues arranged in a cyclic, Hoogsteen hydrogen bonded configuration. \ce{K+} ions reside within the central channel of the G-quadruplexes, where each ion is sandwiched between adjacent G-quartets and coordinated by eight guanine carbonyl oxygen atoms. Although classical force fields do not explicitly capture coordination interactions, the average K-O distances obtained from the simulations ($\sim$2.75 \AA) are consistent across all systems and agree with experimentally reported cation coordination geometries in G-quadruplex structures.\cite{Bhattacharyya2016,Baldassarri2020} 

To characterize the overall architecture of G-quadruplexes, we first evaluate the planarity of individual G-quartet layers using the DSSR software.\cite{Lu2015} Planarity is quantified as the RMSD of the guanine base atoms from the best-fit plane of each quartet.\cite{Lu2015}  As summarized in Table S2, the average planarity scores are 0.17-0.29 \AA~across all systems, indicating that the G-quartets remain nearly planar throughout the MD simulations. Treating each G-quartet as a rigid structural unit, we next analyze inter-layer geometry using the step parameters Rise and Twist, which describe the vertical separation and relative rotational orientation between adjacent quartets, respectively.\cite{Babcock1994,Olson2001,Lu2003,Lu2020} For G3-G5, MD simulations yield average Rise values of 3.3-3.6 \AA~(Table S3) and Twist values of 24$^\circ$-34$^\circ$ (Table S4), consistent with a right-handed helical organization of the G-quadruplex backbone.\cite{Zalar2023} Representative inter-layer twist geometries are illustrated in Figure \ref{fig:structure}d.

\begin{figure}
	\centering
	\includegraphics[width=0.39\textwidth]{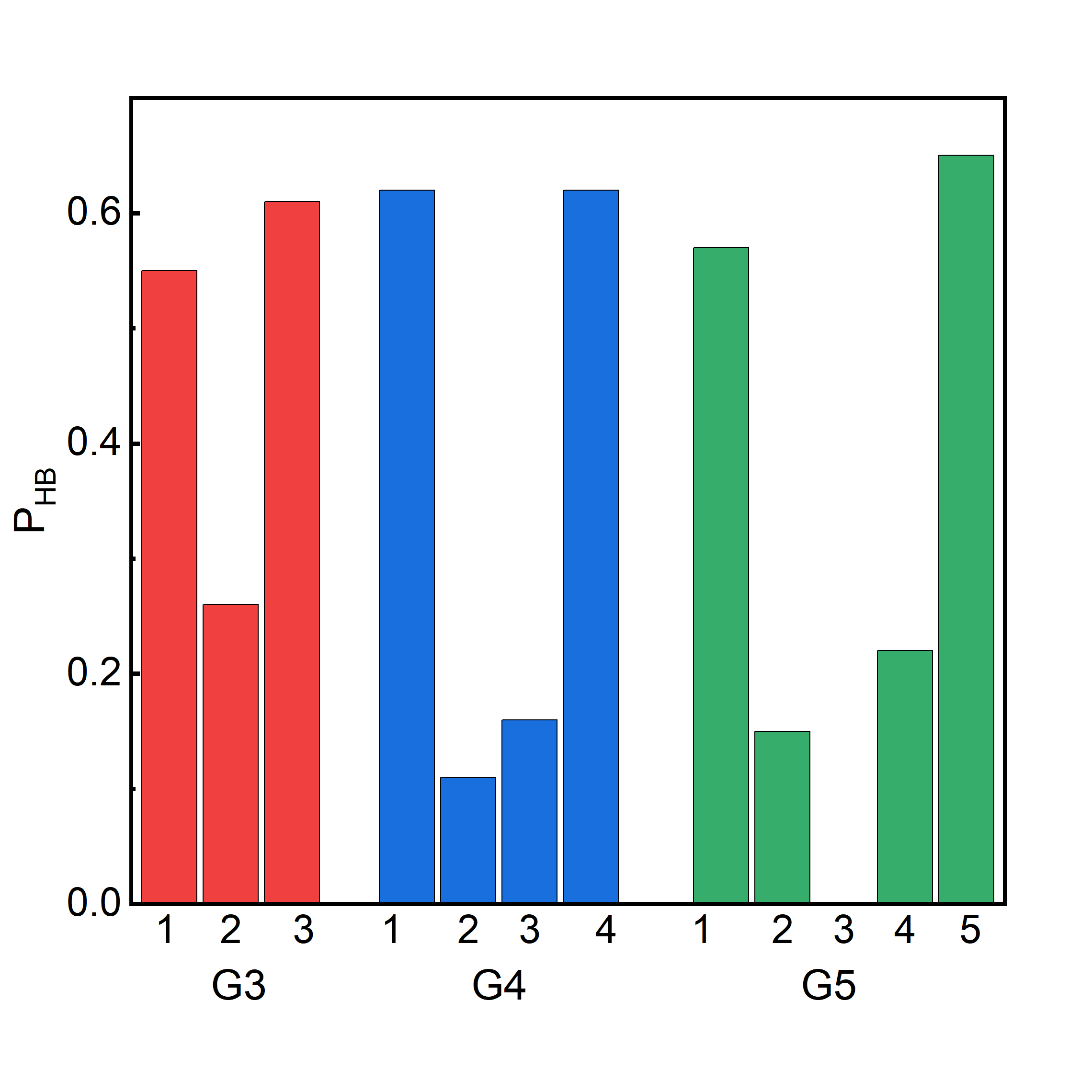}
	\caption{Layer-resolved hydrogen bonding probabilities of guanine C=O groups in G3-G5 obtained from MD simulations.}
	\label{fig:Hbond}
\end{figure}

From Figure \ref{fig:intro}b, neighboring guanine residues within each G-quartet are connected by N1-H$\cdot\cdot\cdot$O6 and N2-H$\cdot\cdot\cdot$N7 Hoogsteen hydrogen bonds. In this work, we focus on the C6=O6 stretching mode as the vibrational chromophore, whose frequency directly reports on hydrogen bonding interactions and local electric fields at the carbonyl site. As such, we analyze the MD trajectories to quantify the probability of C6=O6 participation in N1-H$\cdot\cdot\cdot$O6 hydrogen bonds, $P_{HB}$, for each quartet layer. As shown in Figure \ref{fig:Hbond}, the outer G-quartet layers of G3-G5 display considerable structural symmetry and a strong propensity for hydrogen bonding, with $P_{HB}$ values exceeding 54\%. These interactions show an average donor-acceptor distance of $\langle d_{NO}\rangle=$ 2.88 \AA~and an average N-H-O angle of $\langle\theta_{NHO}\rangle=$ 159.0$^\circ$, consistent with short and nearly linear hydrogen bonds characteristic of well-formed Hoogsteen interactions. 

In contrast, the O6 atoms in the middle G-quartets display substantially reduced hydrogen bonding occupancies. For example, $P_{HB}$ decreases to 26\% for Layer 2 in G3, and to 11\% and 16\% for Layers 2 and 3 in G4, respectively. This effect is most pronounced in G5: Layers 2 and 4 have $P_{HB}$ values of 15\% and 22\%, respectively, while the central Layer 3 shows a negligible $P_{HB}$ of only 0.08\%. This near-zero value indicates an almost complete disruption of the N1-H$\cdot\cdot\cdot$O6 hydrogen bonds in the middle of the stack. Consistent with the reduced $P_{HB}$, the inner-layer Hoogsteen interactions in G3-G5 exhibit distorted geometries, characterized by an increased $\langle d_{NO}\rangle$ of 2.92 \AA~and a greater deviation from linearity, with $\langle\theta_{NHO}\rangle=$ 147.7$^\circ$.

\begin{figure}
	\centering
	\includegraphics[width=0.7\textwidth]{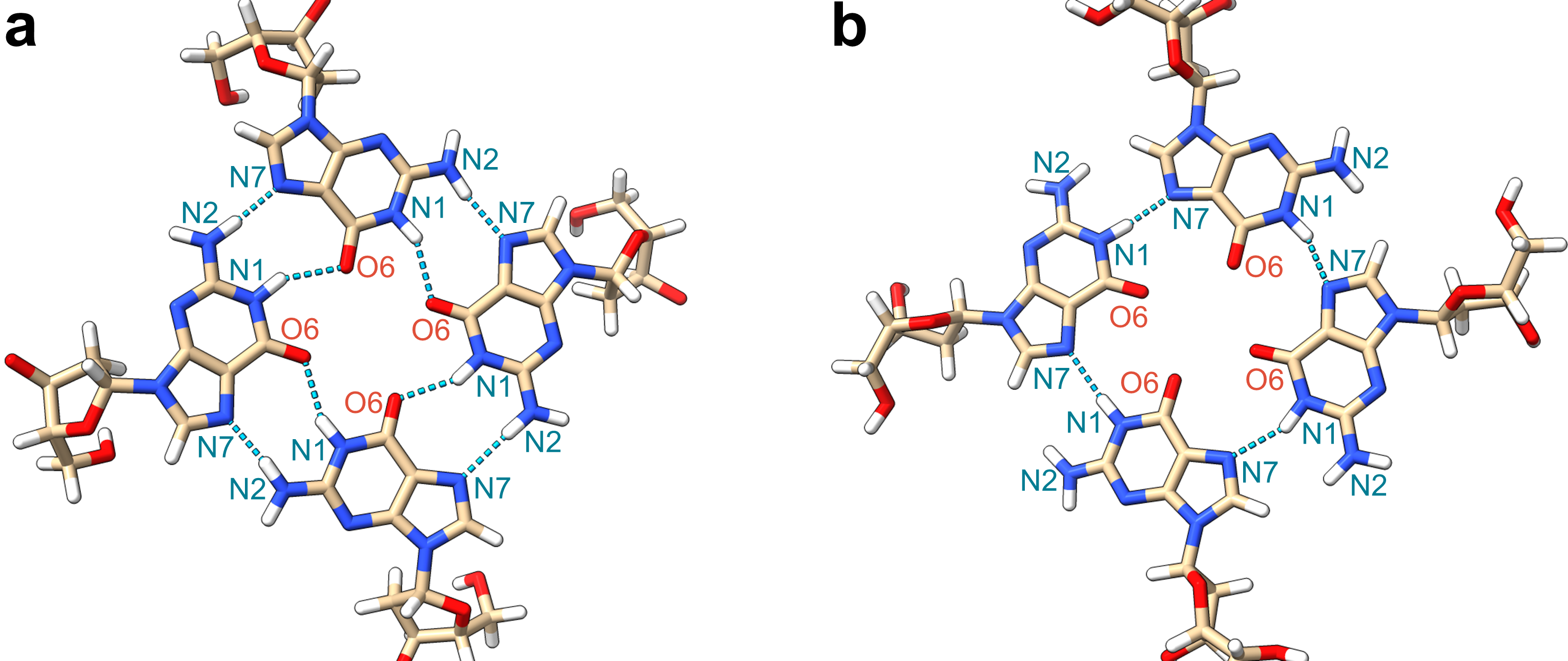}
	\caption{Representative configurations of (a) the outer Layer 1 and (b) the central Layer 3 in G5 obtained from MD simulations, with phosphate groups omitted for clarity. Atoms participating in Hoogsteen hydrogen bonding are labeled, with hydrogen bonds represented by dashed lines.}
	\label{fig:layer}
\end{figure}

Contrary to the common assumption of uniform Hoogsteen hydrogen bonding in G-quadruplex structures, G3-G5 show pronounced structural heterogeneity. Individual G-quartet layers do not adopt equivalent geometries; instead, hydrogen bonding patterns change systematically along the stacking axis. This layer-dependent variation likely arises from the combined effects of inter-quartet helical twist, $\pi-\pi$ stacking constraints, and central ion coordination intrinsic to the G-quadruplex architecture. Collectively, these factors introduce geometric distortions in the Hoogsteen contacts, as illustrated for G5 in Figure \ref{fig:layer}. 

In G5, Layer 1 retains Hoogsteen hydrogen bonding geometries with well-defined N1-H$\cdot\cdot\cdot$O6 and N2-H$\cdot\cdot\cdot$N7 interactions (Figure \ref{fig:layer}a). In Layer 2, these interactions become elongated and increasingly nonlinear, consistent with the reduced $P_{HB}$ observed in Figure \ref{fig:Hbond}. The central Layer 3 shows a more pronounced deviation from canonical geometry: O6 atoms no longer participate in hydrogen bonding, while N1-H groups reorient to form alternative N1-H$\cdot\cdot\cdot$N7 interactions with neighboring guanines (Figure \ref{fig:layer}b). By symmetry, Layers 4 and 5 mirror the behavior of Layers 2 and 1, respectively. Given that Hoogsteen hydrogen bonding is a primary stabilizing force within G-quartet assemblies, the progressive reduction in $P_{HB}$ toward the core of the stack indicates increasing conformational frustrations in longer G-quadruplexes. Among the systems studied, G5 exhibits the most pronounced internal disorder, suggesting that increasing the G-quadruplex length enhances structural heterogeneity in the core region.

The layer-dependent structural heterogeneity is also reflected in the hydration patterns of the G-quadruplexes. As shown in Figure S2, the radial distribution functions (RDFs) between the guanine O6 atoms and the O atoms of water molecules reveal pronounced differences in solvent accessibility between the outer and inner G-quartet layers. The outer G-quartets exhibit a well-defined first hydration shell at an O6-O distance of $\sim$3.4 \AA, indicating direct exposure of the terminal carbonyl groups to the surrounding solvent. Consistent with the overall structural symmetry of the G-quadruplexes, equivalent outer layers display nearly identical RDF profiles. In contrast, the inner G-quartets show their first RDF maxima at O6-O distances greater than 6.5 \AA, demonstrating substantially reduced solvent accessibility of  these carbonyl groups within the G-quadruplex stack. Equivalent inner layers likewise display similar RDF profiles. Among all systems, the central Layer 3 of G5 exhibits the weakest first hydration shell, as evidenced by the substantially lower intensity of its first RDF peak, reflecting the most restricted solvent accessibility at the center of the G-quadruplex. 

\subsection{Linear and 2D IR Spectra of G-Quadruplexes}

From the MD simulations, we have applied the mixed quantum/classical approach to calculate the linear and 2D IR spectra of the G-quadruplexes in both unlabeled and $^{13}$C/$^{15}$N isotope-labeled forms. The following steps are carried out:

(1) At each MD step, we calculate the electric fields acting on the C6, O6 and N1 atoms of each guanine base. The fields are computed from all nucleic acid atoms excluding those belonging to the guanine residue under consideration, as well as from solvent molecules and \ce{K+} ions located within 35 \AA~of the chromophore. This relatively large cutoff distance is adopted to ensure adequate inclusion of long-range electrostatic interactions from positively charged \ce{K+} ions in the bulk solution, as discussed in the Supporting Information.

(2) Using the GT$_2$U$_2$ frequency map developed in our previous work (Eq. \ref{eq:freqmap}),\cite{Jiang2019} we calculate the site frequency of the C=O stretching mode for each guanine base from the instantaneous electric fields. For $^{13}$C/$^{15}$N-labeled guanine residues, the calculated site frequencies are reduced by 48 cm$^{-1}$ relative to those of unlabeled guanine, as determined from electronic structure calculations (see Methods).

(3) At each MD step, we compute the excitonic coupling constants between each pair of the guanine C=O groups using the TCC model.\cite{Jiang2020}

(4) We then evaluate the transition dipole moment of each C=O chromophore. The transition dipoles are positioned at the midpoint of the C=O bond with a magnitude of 2.57 D \AA$^{-1}$ u$^{-1/2}$, and are oriented from O6 toward N1 with a tilt angle of 3.65$^\circ$ relative to the C=O bond.\cite{Jiang2019}

(5) We calculate the IR absorption spectra of a G-quadruplex using Eq. \ref{eq:IR}. The corresponding 2D IR spectra are calculated with the NISE program\cite{jansen2006,jansen2009,jansen2010,jansen2012,jansen2013,jansen2023} under parallel pump-probe polarization conditions. An anharmonicity of 14 cm$^{-1}$ is used in the exciton Hamiltonian.  

\begin{figure}
	\centering
	\includegraphics[width=0.39\textwidth]{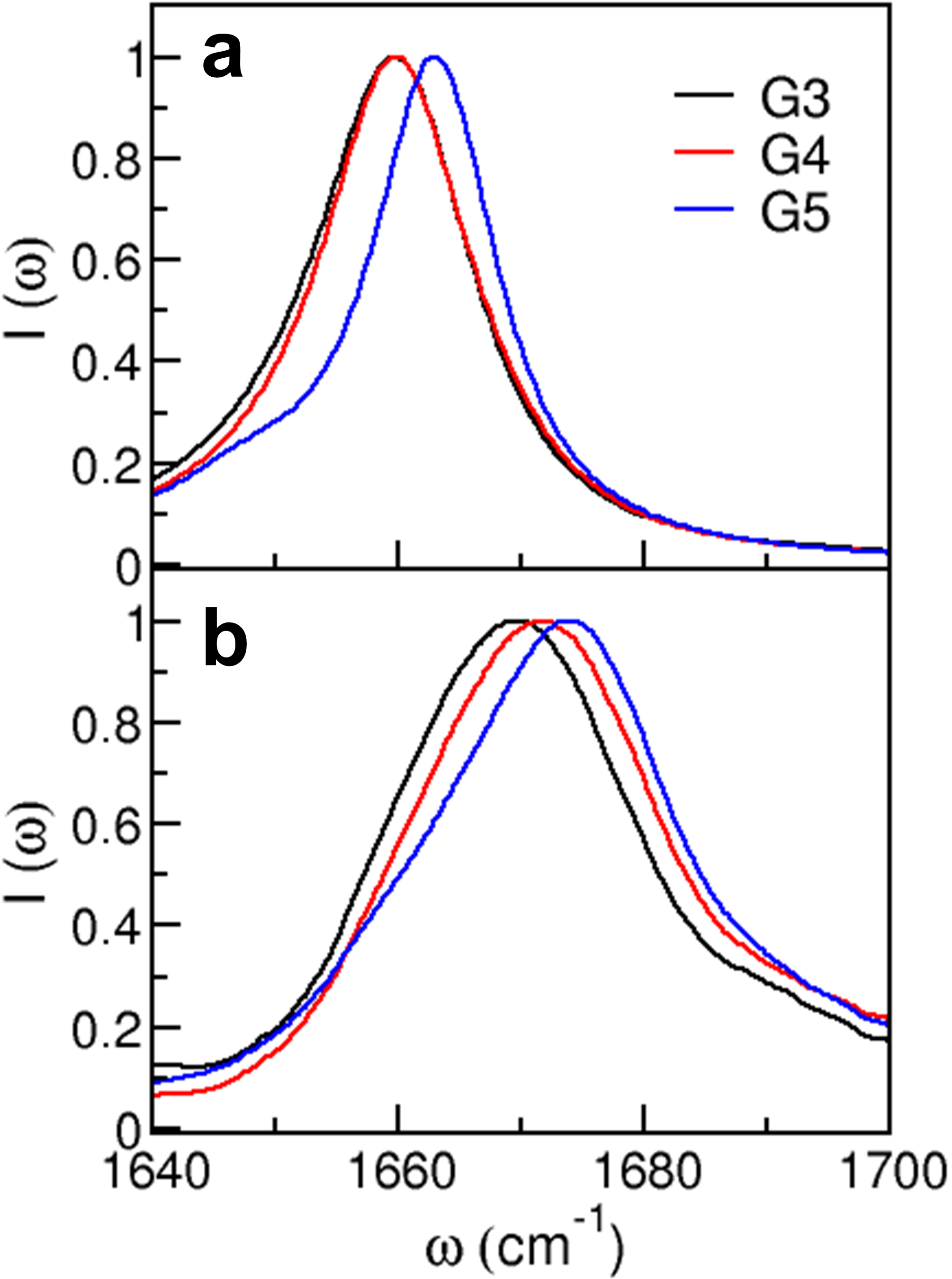}
	\caption{(a) Theoretical and (b) experimental IR spectra of G3, G4 and G5 in aqueous solution with 40 mM \ce{K+} ions. Spectra are normalized to the intensity of their respective maximum peaks.}
	\label{fig:IR}
\end{figure}

As shown in Figures \ref{fig:IR} and S4, both the theoretical and experimental IR spectra of G3-G5 exhibit a single dominant absorption band in the 1640--1800 cm$^{-1}$ region, which arises from coupled C=O stretching vibrations of the guanine bases. As the number of G-quartet layers increases, the calculated peak positions undergo a progressive blue shift, consistent with the experimentally observed trend. The dominant peak is located at 1659.9 cm$^{-1}$ for both G3 and G4 and shifts to 1662.8 cm$^{-1}$ for G5. These frequencies are in reasonable agreement  with the experimental peak positions of 1669.8, 1671.7 and 1673.9 cm$^{-1}$, with deviations of less than 12 cm$^{-1}$. In addition to the main absorption band, the calculated G5 spectrum exhibits a weak shoulder near 1647 cm$^{-1}$, corresponding to an experimental feature observed at approximately 1660 cm$^{-1}$.

\begin{figure}
	\centering
	\includegraphics[width=\textwidth]{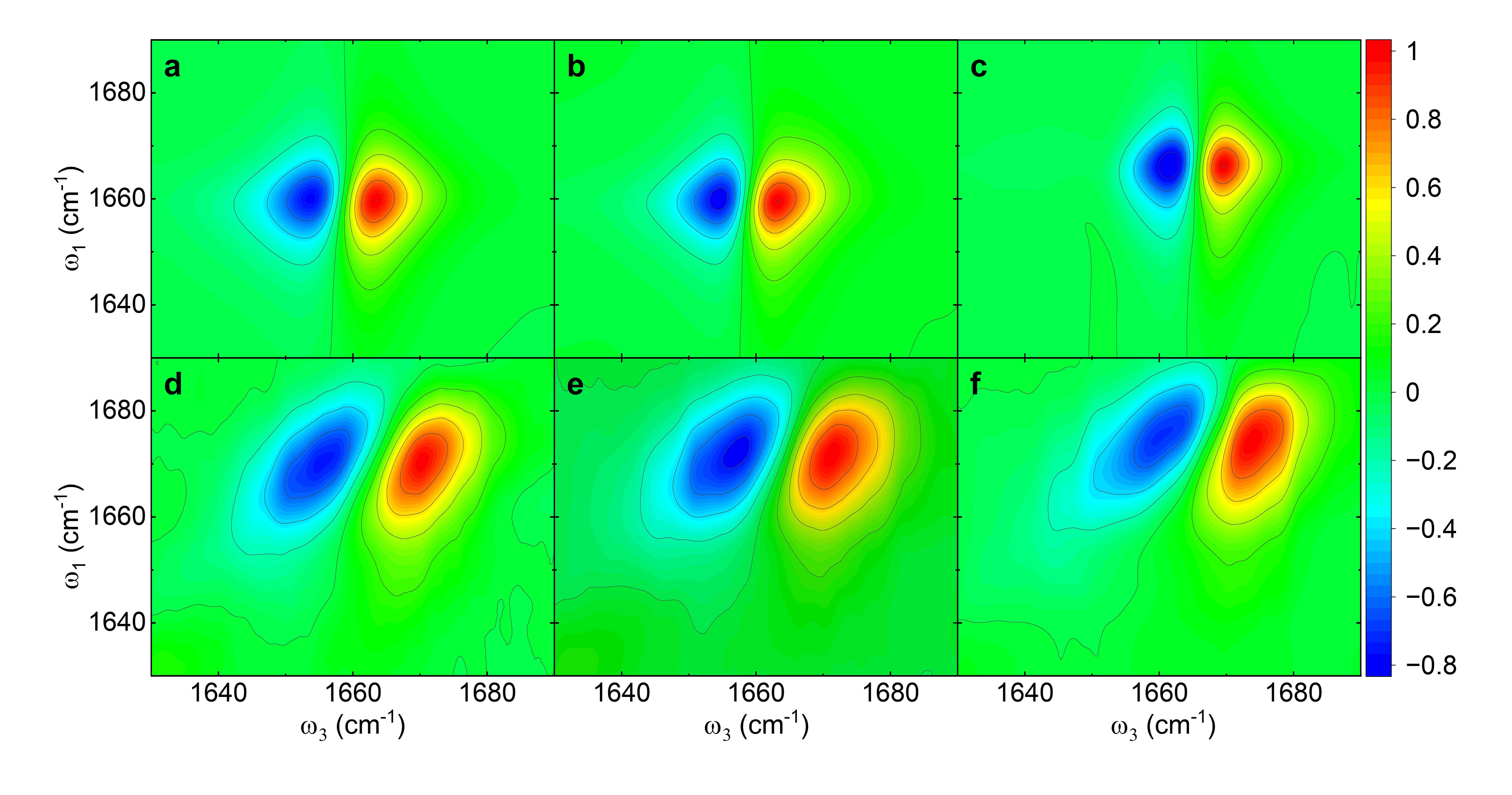}
	\caption{Theoretical 2D IR spectra of (a) G3, (b) G4 and (c) G5 in \ce{D2O}, together with the corresponding experimental spectra shown in (d-f). All spectra are obtained with parallel pump-probe polarization conditions and are normalized to their respective maximum intensities.}
	\label{fig:2DIR}
\end{figure}

Consistent with the IR absorption spectra, the 2D IR spectra of the G-quadruplexes display a pair of intense diagonal features in the 1640-1800 cm$^{-1}$ region (Figures \ref{fig:2DIR} and S5). In the calculated G3 spectrum (Figure \ref{fig:2DIR}a), the positive peak is centered at a pump frequency ($\omega_1$) of 1660.0 cm$^{-1}$ and a probe frequency ($\omega_3$) of 1663.3 cm$^{-1}$. It arises from the $0\rightarrow 1$ vibrational transition of the guanine C=O stretching modes, with contributions from ground-state bleach and stimulated emission. The negative peak, which originates from excited-state absorption associated with the $1\rightarrow 2$ transition, appears at the same pump frequency ($\omega_1=$ 1660.0 cm$^{-1}$) but is shifted to a lower probe frequency of $\omega_3=$ 1653.3 cm$^{-1}$. The separation between the positive and negative features along the $\omega_3$ axis reflects the vibrational anharmonicity of the coupled C=O modes. 

The calculated 2D IR spectra exhibit the same size-dependent frequency trend observed in the IR absorption spectra. The positive diagonal peak occurs at $\omega_3=$ 1663.3 cm$^{-1}$ for both G3 and G4 and shifts to $\omega_3=$ 1666.7 cm$^{-1}$ for G5 (Figure \ref{fig:2DIR}a-c). These values are consistent with the corresponding experimental peak positions of 1669.8, 1670.8 and 1673.8 cm$^{-1}$, respectively (Figure \ref{fig:2DIR}d-f). 
The agreement between the calculated and experimental linear and 2D IR spectra, including their size-dependent trends, supports the validity of the G3-G5 structural models. It further demonstrates that the combined MD simulation and spectroscopy modeling approach captures the essential structural and vibrational changes accompanying G-quadruplex elongation. 

Despite this overall agreement, several differences between the calculated and experimental spectra remain. Most notably, the calculations underestimate the blue shifts of G4 and G5 relative to G3 and produce substantially narrower line shapes. The calculated IR spectra have full widths at half maximum (FWHM) of 12-16 cm$^{-1}$, compared with approximately 24 cm$^{-1}$ experimentally. Similarly, the experimental 2D IR spectra exhibit greater diagonal broadening of both the 0$\rightarrow$1 and 1$\rightarrow$2 features. Additional experimental IR absorption features near 1630 and 1705 cm$^{-1}$ (Figure S4) are also absent from the calculated spectra. Finally, the diagonal anharmonic shifts are uniformly larger in the experimental 2D IR spectra than in the calculations, which use a fixed anharmonicity of 14 cm$^{-1}$ derived from  deoxyguanosine 5$^\prime$-monophosphate (dGMP) in \ce{D2O}.\cite{Krummel2003} 

These discrepancies likely arise from differences between the computational and experimental systems, approximations in the spectroscopic models, and limited conformational sampling. First, the simulations employ (dG)$_n$ strands to assemble G-quadruplexes, whereas the experiments use d(TG$_n$T) oligonucleotides. The terminal thymine residues suppress aggregation and facilitate the formation of homogeneous G-quadruplex samples, but also introduce additional C=O and C=C chromophores and conformational heterogeneity absent from the simulations. These thymine chromophores contribute to the experimental absorption features near 1630 cm$^{-1}$ and 1705 cm$^{-1}$ and to spectral broadening. Nevertheless, comparison between the theoretical and experimental spectra remains appropriate because the eight terminal thymine residues constitute only a small fraction of the vibrational chromophores in each G-quadruplex. Their conformational flexibility also produces broad, low-intensity features in the 1600-1800 cm$^{-1}$ region, with limited contributions to the dominant guanine vibrational bands. Second, the calculated spectra are subject to approximations in the GT$_2$U$_2$ frequency map, TCC model, and classical force field, which affect the C=O site frequencies and inter-chromophore couplings. The fixed anharmonicity derived from free dGMP may also be inadequate for guanine C=O groups in G-quadruplexes, where Hoogsteen hydrogen bonding, base stacking and \ce{K+} coordination alter their vibrational potential energy surfaces and effective anharmonicities. Finally, the 2 ns MD simulations may not fully sample the conformational ensemble and slower structural fluctuations of the G-quadruplexes. These include backbone motions, fluctuations in Hoogsteen hydrogen bonding, and \ce{K+} binding and rearrangement, particularly at the experimental \ce{K+} concentration of 40 mM.\cite{Price2020} Limited sampling of these processes may underestimate the structural and electrostatic heterogeneity that contributes to the broader line shapes and larger frequency shifts observed experimentally.

\subsection{$^{13}$C/$^{15}$N Isotope Labeling of G5}
Structurally, G3, G4 and G5 consist of four strands of (dG)$_n$ oligonucleotides and contain 3, 4 and 5 stacked G-quartets, respectively (Figure \ref{fig:structure}). Accordingly, they possess 12, 16 and 20 carbonyl chromophores that absorb in the 1600-1800 cm$^{-1}$ region. The distribution of site frequencies among the C=O stretching chromophores, together with their vibrational couplings, gives rise to broadened features in both the linear and 2D IR spectra. Isotope labeling provides an effective strategy for disentangling vibrational contributions from individual chromophores within this coupled manifold. In the experimental studies, $^{13}$C and $^{15}$N isotopes are incorporated at all C and N positions of the third guanine residue in the d(TG$_5$T) sequence, resulting in uniform isotope labeling of the central G-quartet layer in the G5 quadruplex.\cite{Price2020}  

\begin{figure}
	\centering
	\includegraphics[width=0.5\textwidth]{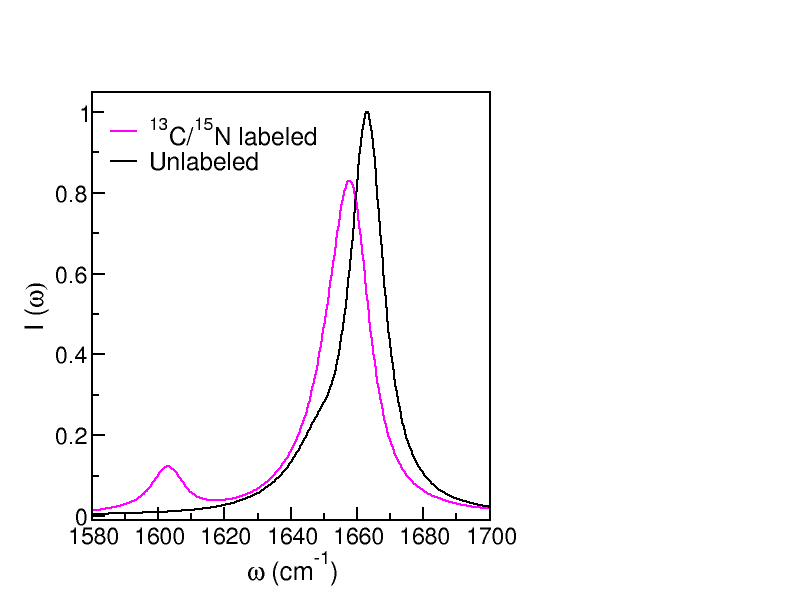}
	\caption{Theoretical IR spectra of unlabeled and $^{13}$C/$^{15}$N labeled G5 in \ce{D2O}. All spectra are normalized to the maximum peak intensity of the unlabeled spectrum.}
	\label{fig:IR_iso}
\end{figure}

Our density functional theory (DFT) calculations show that $^{13}$C/$^{15}$N isotope substitution  reduces the site frequency of a C=O stretching mode by 48 cm$^{-1}$. Following the experimental conditions, we compute the IR absorption spectrum of G5 with $^{13}$C/$^{15}$N labels applied to the central Layer 3. As shown in Figure  \ref{fig:IR_iso}, isotope labeling induces a red shift of the main absorption band from 1662.8 cm$^{-1}$ to 1657.8 cm$^{-1}$. This shift is accompanied by a reduction in peak intensity and a modest broadening of the linewidth, with the FWHM increasing from 12.8 cm$^{-1}$ to 15.8 cm$^{-1}$. Moreover, a distinct isotope band emerges at 1602.8 cm$^{-1}$, effectively separating the C=O stretching contributions of the labeled G-quartet layer from the main absorption band and enabling layer-specific spectral characterization. 

\begin{figure}
	\centering
	\includegraphics[width=\textwidth]{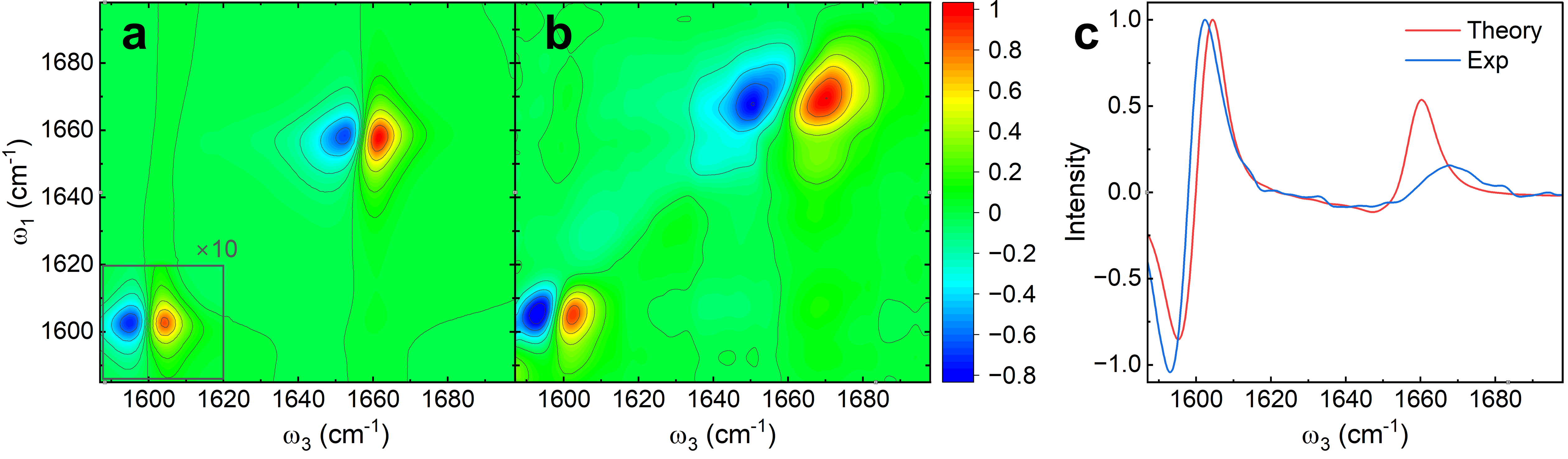}
	\caption{(a) Theoretical and (b) experimental 2D IR spectra of $^{13}$C/$^{15}$N labeled G5 in \ce{D2O}. In the calculated spectrum, the region with $\omega_1$ and $\omega_3$ between 1580 and 1620 cm$^{-1}$ is magnified by a factor of 10 to enhance visibility. All spectra are obtained with parallel pump-probe polarizations and are normalized to their respective maximum intensities. (c) One-dimensional slices through the 2D IR spectra taken at the isotope peak position ($\omega_1=$ 1603.3 cm$^{-1}$ for the calculated spectrum and $\omega_1=$ 1605.2 cm$^{-1}$ for the experimental spectrum). The slice intensities are normalized to their respective maxima.}
	\label{fig:2DIR_iso}
\end{figure}

As shown in Figure \ref{fig:2DIR_iso}, these features become more pronounced in the 2D IR spectrum. In the theoretical spectrum, incorporation of $^{13}$C/$^{15}$N isotope labels induces a red shift of the positive peak in the main spectral region to $\omega_3=$ 1661.7 cm$^{-1}$. This calculated shift of 5 cm$^{-1}$ relative to the unlabeled system agrees with the experimentally observed shift of 3 cm$^{-1}$. Furthermore, the theoretical spectrum exhibits a pair of diagonal features at $\omega_3=$ 1605.0 cm$^{-1}$ and 1595.0 cm$^{-1}$, corresponding to the C=O stretching modes of the $^{13}$C/$^{15}$N labeled middle G-quartet layer. These predicted peak positions are also in good agreement with the experimental values of $\omega_3=$ 1602.1 and 1593.1 cm$^{-1}$. Note that the isotope peak in the theoretical spectrum is significantly weaker than that observed in experiment, where its intensity is comparable to that of the main peak (Figure \ref{fig:2DIR_iso}a and b). This discrepancy likely arises from the dependence of the transition dipole moments of the C=O chromophores on \ce{K+} coordination to the guanine bases, representing a form of vibrational non-Condon effects.\cite{Schmidt2005,Corcelli2005,Qian2024a} Because such metal-ion coordination involves changes in the electronic structure of the chromophores, this intensity modulation is not captured by the current form of our theoretical model.

To further evaluate the spectroscopic signatures of the $^{13}$C/$^{15}$N-labeled carbonyl modes, we extract one-dimensional slices through the 2D IR spectra at the isotope peak position ($\omega_1=$ 1603.3 cm$^{-1}$ for the calculated spectrum and $\omega_1=$ 1605.2 cm$^{-1}$ for the experimental spectrum). As shown in Figure \ref{fig:2DIR_iso}c, the resulting slices show good agreement between theory and experiment. The experimental slice contains two positive peaks at $\omega_3=$ 1602.1 and 1667.7 cm$^{-1}$, corresponding to the diagonal response of the $^{13}$C/$^{15}$N-labeled carbonyl modes and the cross peak arising from vibrational couplings between the labeled and unlabeled chromophores, respectively. A negative peak at $\omega_3=$ 1593.1 cm$^{-1}$ is also observed and is assigned to the $1\rightarrow 2$ excited-state absorption of the isotopically labeled modes. Consistent with these observations, the calculated slice displays a dominant diagonal peak at $\omega_3=$ 1605.0 cm$^{-1}$ together with a weaker cross peak at $\omega_3=$ 1660.0 cm$^{-1}$, while a negative feature appears at 1595.0 cm$^{-1}$. The ability of the simulation to reproduce the diagonal peak, excited-state absorption, and cross-peak responses demonstrates that the theoretical spectroscopy framework captures not only the local vibrational properties of the labeled C=O stretching modes but also their coupling to unlabeled carbonyl modes in neighboring G-quartet layers.

\subsection{Vibrational Hamiltonian Analysis of G-quadruplexes} 
The G3-G5 systems provide well-defined models for evaluating the vibrational Hamiltonian, $\kappa$, of nucleic acids, as all chromophores correspond to guanine C=O groups arranged in an ordered structural framework. We therefore extract $\kappa$ from MD simulations to elucidate the origins of the observed linear and 2D IR spectral features and establish their connection to the molecular structure of G-quadruplexes. Our theoretical approach enables decomposition of $\kappa$ into its components: the site frequencies of individual C=O chromophores and the vibrational couplings between them (Eq. \ref{eq:Hamil}). 

\subsubsection{C=O Site Frequencies and Electrostatic Modulation}
\begin{figure}
	\centering
	\includegraphics[width=0.39\textwidth]{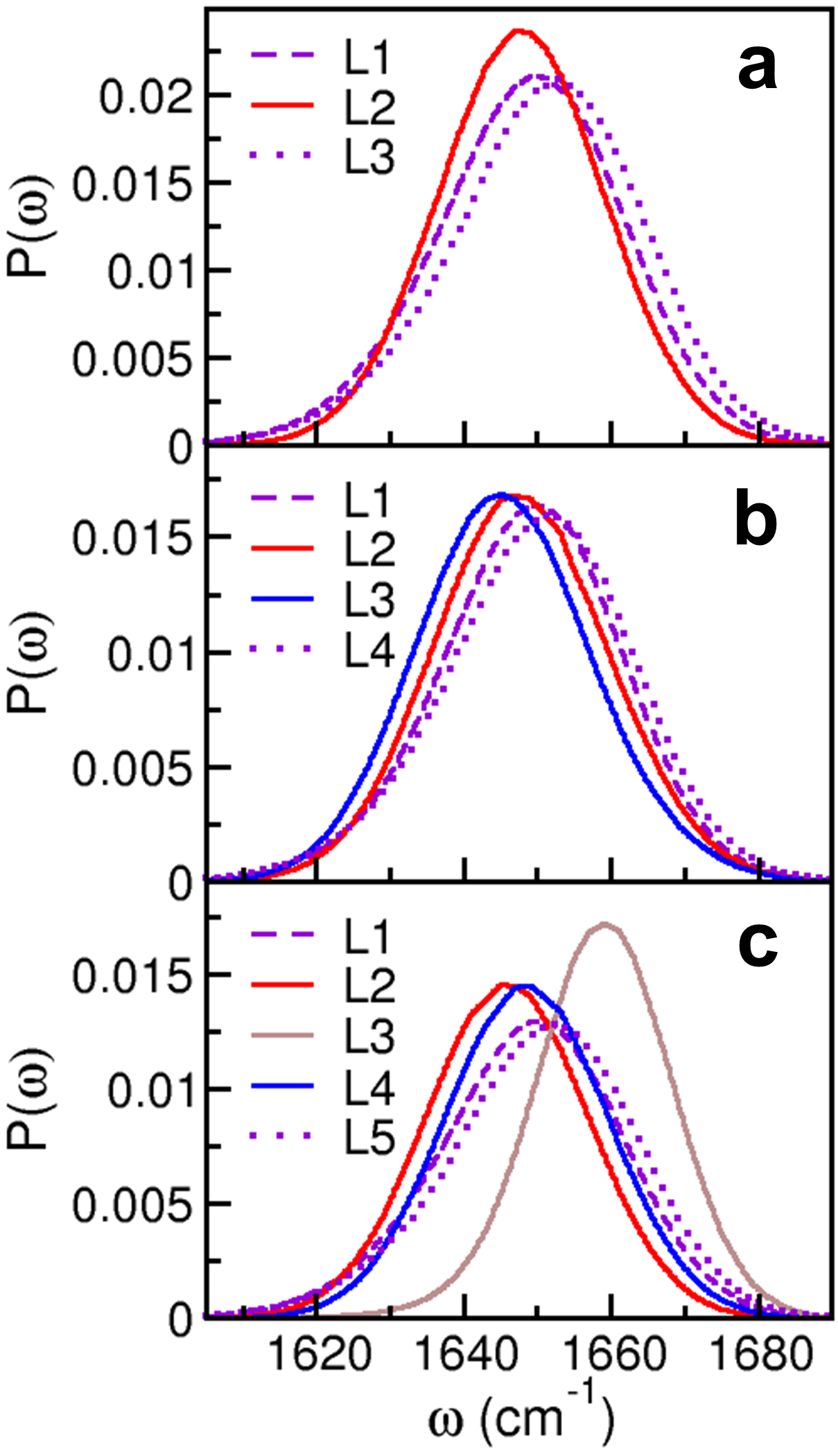}
	\caption{Probability distributions of C=O site frequencies for each G-quartet layer in (a) G3, (b) G4 and (c) G5. In each G-quadruplex, dashed and dotted lines denote the distributions of the outer layers, while solid lines represent the middle layers.}
	\label{fig:freqdist}
\end{figure}

Given the number of C=O chromophores in G3, G4 and G5, their vibrational Hamiltonians are represented by 12$\times$12, 16$\times$16 and 20$\times$20 matrices, respectively. The diagonal elements of $\kappa$ are the site frequencies of the guanine C=O stretching modes, which are determined from the local electric fields acting on the C6, O6 and N1 atoms using the GT$_2$U$_2$ frequency map.\cite{Jiang2019} To characterize fluctuations in these frequencies, we compute the probability distributions, $P(\omega)$, for each G-quartet layer in G3-G5 over the MD trajectories. As shown in Figure \ref{fig:freqdist}, $P(\omega)$ for the outer layers exhibits considerable symmetry within each G-quadruplex: in G3, Layers 1 and 3 display comparable distributions; in G4, Layers 1 and 4 are similar; and in G5, Layers 1 and 5 closely resemble each other. This pattern reflects the structural equivalence of outer layers positioned symmetrically about the stacking axis. In contrast, the middle layers exhibit distinct spectral characteristics. This difference arises from their unique structural environment, including reduced Hoogsteen hydrogen bonding propensity and enhanced base-cation interactions, which modulate the local electric fields and, consequently, the C=O site frequencies. 

From the distributions $P(\omega)$, we compute the average C=O site frequencies, $\langle\omega_i\rangle$, for each G-quartet layer in G3-G5. As shown in Figure S6, $\langle\omega_i\rangle$ spans a relatively narrow range of 1645-1659 cm$^{-1}$, reflecting the common chemical identity of the guanine C=O chromophores, with systematic variations depending on the local environments across the G-quadruplexes. Similar to the behavior of $P(\omega)$,  the average site frequencies exhibit approximate symmetry across each structure, with the middle layers deviating noticeably from the outer layers. Interestingly, $\langle\omega_i\rangle$ values are uniformly red shifted by about 10 cm$^{-1}$ relative to the corresponding peak positions in their IR absorption spectra. This difference indicates that, although the site frequencies define the overall spectral window of the C=O stretching band, they do not fully determine the observed spectral features. Additional effects, particularly vibrational coupling between chromophores and the resulting delocalization of normal modes, play a crucial role in shaping the final IR spectra. 

Compared with canonical B-form DNA double helices, guanine C=O groups in G3-G5 reside in a markedly different structural environment. In G-quadruplexes, these carbonyl groups are oriented toward the central channel, where they are in close proximity to coordinated \ce{K+} ions. Rather than participating in Watson-Crick base pairing, they form Hoogsteen hydrogen bonds with the N1-H groups of adjacent guanine residues within planar G-quartets, which stack to define the overall architecture. These structural features substantially modulate the site frequencies of the C=O chromophores. To quantify these contributions spectroscopically, we evaluate $\langle\omega_i\rangle$ relative to the intercept of the GT$_2$U$_2$ frequency map (1716 cm$^{-1}$), defined as $\Delta\langle\omega_i\rangle$, and decompose it into contributions from coordinated \ce{K+} ions, neighboring residues within the same G-quartet, residues in adjacent (above and below) G-quartet layers, and the surrounding solvent molecules and counterions (Eq. \ref{eq:decomp}).

\begin{figure}
	\centering
	\includegraphics[width=0.5\textwidth]{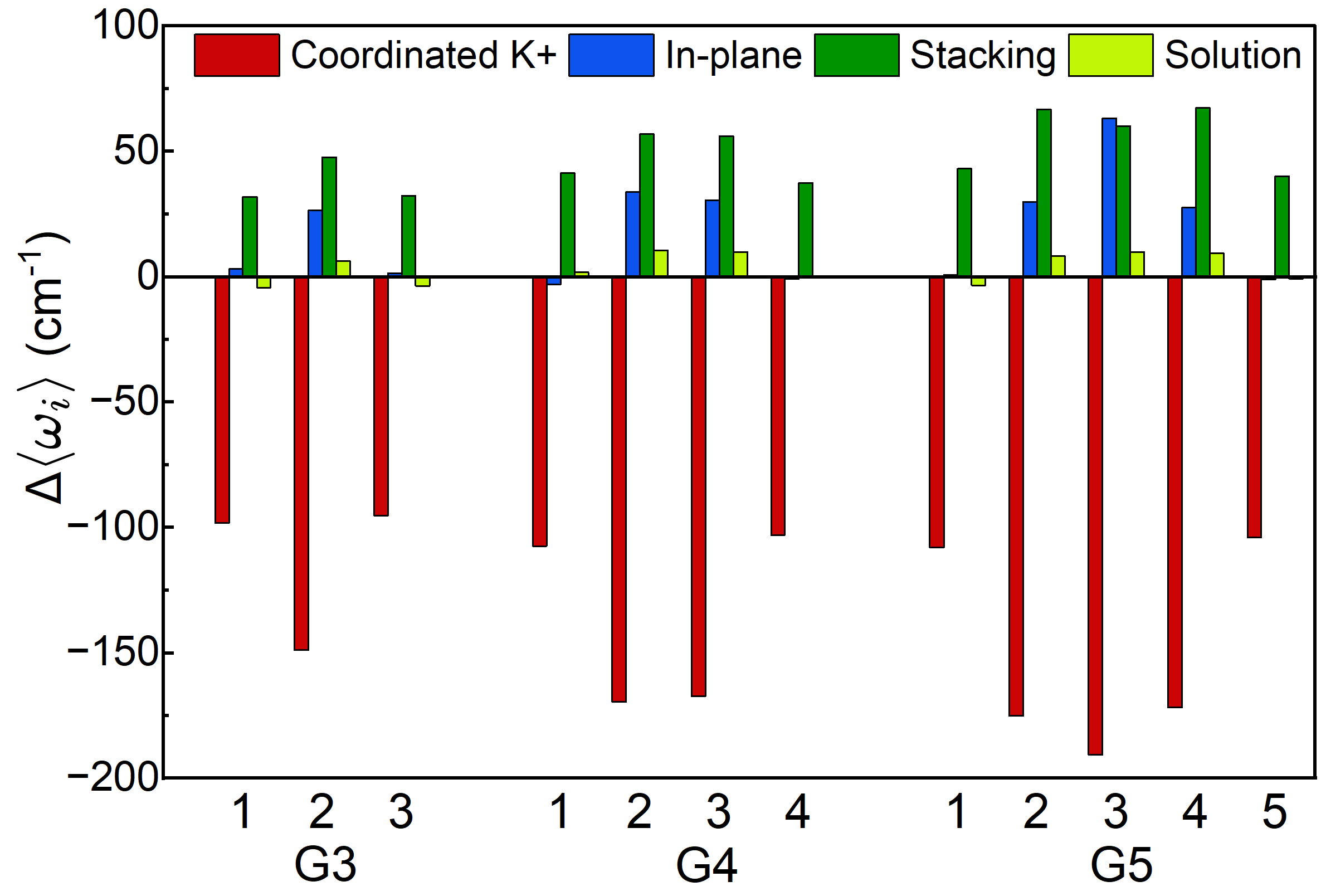}
	\caption{Layer-resolved decomposition of average C=O site frequencies, relative to the intercept of the GT$_2$U$_2$ frequency map (1716 cm$^{-1}$), into contributions from coordinated \ce{K+} ions, in-plane G-quartet residues (in-plane), adjacent stacked layers (stacking), and the solvent and counterions environment (solution) for G3-G5.}
    \label{fig:freq_decomp}
\end{figure}

As shown in Figure \ref{fig:freq_decomp}, coordinated \ce{K+} ions induce substantial red shifts in the C=O site frequencies that exceed 95 cm$^{-1}$. This effect is most pronounced in the middle layers, where $\Delta\langle\omega_i\rangle$ ranges from -148 to -190 cm$^{-1}$,  reflecting coordination of \ce{K+} ions on both sides of the C=O chromophores. In contrast, terminal G-quartet layers experience smaller shifts due to \ce{K+} coordination on only one side. Despite these strong electrostatic perturbations, the predicted peak positions in both linear and 2D IR spectra remain within 12 cm$^{-1}$ of experimental values (Figures \ref{fig:IR}, \ref{fig:2DIR} and \ref{fig:2DIR_iso}). This level of agreement demonstrates that the GT$_2$U$_2$ frequency map remains robust even under the intense electric fields generated by closely coordinated cations.

The cation-induced red shifts are partially offset by contributions from neighboring guanine residues within the same G-quartet layers, adjacent stacked layers, and the surrounding solvent and ionic environment, with the magnitude of $\Delta\langle\omega_i\rangle$ from these contributions generally increasing from the outer to middle layers of each G-quadruplex. In-plane contributions exhibit both red- and blue-shifting effects depending on the layer geometry. In terminal layers, where canonical Hoogsteen hydrogen bonding is preserved (Figure \ref{fig:layer}a), these interactions produce only minor shifts of approximately $\pm$3 cm$^{-1}$. In contrast, in middle layers with distorted Hoogsteen hydrogen bonds, in-plane interactions give rise to pronounced blue shifts, reaching $\sim$30 cm$^{-1}$ in Layer 2 of G3, Layers 2-3 of G4, and Layers 2 and 4 of G5. In the extreme case of the central Layer 3 of G5, where Hoogsteen hydrogen bonding at the carbonyl site is largely absent (Figure \ref{fig:layer}b), a substantial blue shift of 63.3 cm$^{-1}$ is observed. $\Delta\langle\omega_i\rangle$ from stacked G-quartet layers are consistently positive, ranging from 31.9 to 67.3 cm$^{-1}$, reflecting strong inter-layer electrostatic interactions. Finally, the solvent and ionic environment contributes relatively weakly (-4.3 to 10.6 cm$^{-1}$), as the C=O chromophores are largely buried within the G-quadruplex core and shielded from solvent exposure. 

The interplay of cation coordination, in-plane interactions, inter-layer stacking, and the solvent and ionic environment leads to substantial cancellation, with 24\%-41\% of the opposing contributions to the C=O site frequencies offsetting one another. As a result, the net frequency shifts are modest and highly sensitive to layer-specific structural variations. In G3 and G4, the middle layers exhibit a small net red shift of $\sim$3 cm$^{-1}$ relative to the outer layers, reflecting a near balance between cation-induced red shifts and compensating interactions in these shorter G-quadruplex motifs. In contrast, G5 displays qualitatively different behavior: while Layers 2 and 4 show modest red shifts of $\sim$2 cm$^{-1}$, the central Layer 3 exhibits a pronounced blue shift of 10 cm$^{-1}$. This deviation arises from the distinct structural environment of the central layer in this larger G-quadruplex, where guanine C=O groups are largely devoid of hydrogen bonding interactions, leading to a reorganization of the local electrostatic environment and consequent shifts in the C=O stretching frequencies. Notably, this pronounced blue shift in the central layer contributes significantly to the overall blue shift observed in the IR absorption spectrum of G5, directly linking layer-specific structural heterogeneity to its spectroscopic signature.

\subsubsection{C=O Vibrational Couplings and G-Quartet Geometry}
\begin{figure}
	\centering
	\includegraphics[width=\textwidth]{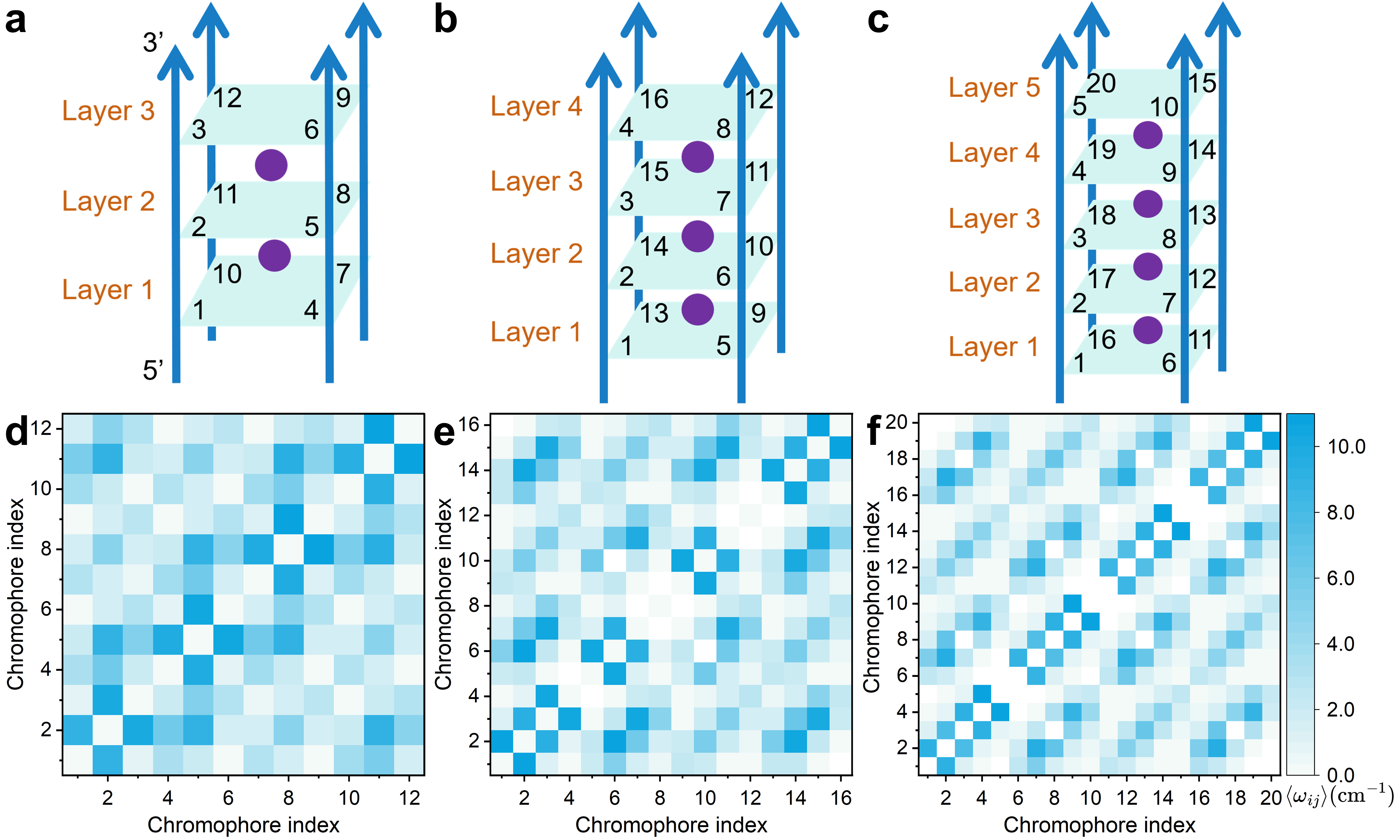}
	\caption{Schematic representations of (a) G3, (b) G4 and (c) G5, with residue (chromophore) indices and G-quartet layers labeled. Heat maps of the average coupling constants, $\langle\omega_{ij}\rangle$, between C=O groups for (d) G3, (e) G4, and (f) G5. Coupling values are reported in cm$^{-1}$; diagonal elements ($i=j$) are set to 0.}
	\label{fig:coup}
\end{figure}

The off-diagonal elements of $\kappa$ represent the vibrational couplings between C=O chromophores. These couplings depend on the separation and relative orientation between the guanine bases as described using the TCC model.\cite{Jiang2020} From the MD simulations, we obtain the average coupling constants, $\langle\omega_{ij}\rangle$, for G3-G5, as shown in Figure \ref{fig:coup}.  In contrast to A- and B-form DNA double helices, where the average coupling constants span both positive and negative values due to a broad  distribution of base orientations,\cite{Meng2023} the $\langle\omega_{ij}\rangle$ values in G3, G4 and G5 range from -0.2 to 13.5 cm$^{-1}$ and are predominantly positive. This behavior reflects the constrained and near-planar arrangement of guanine bases within stacked G-quartets, which favors positive transition charge interactions. 

As shown in Figure \ref{fig:coup}, G3-G5 exhibit distinct coupling patterns that directly reflect their underlying structural organization. Because the average site frequencies of individual C=O groups differ by only a few cm$^{-1}$, even moderate couplings ($\langle\omega_{ij}\rangle\ge$ 2 cm$^{-1}$) are sufficient to induce significant mode mixing  and promote  the formation of delocalized vibrational normal modes. Three structural motifs give rise to the largest coupling constants. First, near-diagonal elements in Figure \ref{fig:coup} correspond to interactions between neighboring guanosine residues linked by phosphodiester bonds. These through-bond couplings are among the strongest in the system, with $\langle\omega_{ij}\rangle$ values in the range  of 8-11 cm$^{-1}$. Second, guanine residues within the same G-quartet layer exhibit substantial couplings due to their close spatial proximity and well-defined geometric arrangement. For residues connected via Hoogsteen hydrogen bonding within a layer, $\langle\omega_{ij}\rangle$ typically exceeds 2.5 cm$^{-1}$ and, in the middle G-quartet layers, can exceed 8 cm$^{-1}$.  Third, considerable couplings are also observed between guanine bases in adjacent stacked G-quartets, with $\langle\omega_{ij}\rangle\sim$ 5 cm$^{-1}$. These inter-layer couplings facilitate vibrational delocalization along the stacking axis, making $^{13}$C/$^{15}$N isotope labeling of an entire G-quartet layer an effective strategy to selectively disrupt these coupling networks.

Interestingly, the magnitude of intra-layer coupling is strongly correlated with the integrity of the Hoogsteen hydrogen bonding network. G-quartet layers with fewer or distorted Hoogsteen interactions exhibit markedly enhanced coupling constants. In the middle layers of G3 and G4, $\langle\omega_{ij}\rangle$ ranges from 8 to 10 cm$^{-1}$. In G5, Layers 2 and 4 exhibit $\langle\omega_{ij}\rangle\sim$ 9 cm$^{-1}$, whereas Layer 3 has significantly larger couplings, with  $\langle\omega_{ij}\rangle\ge$ 13.3 cm$^{-1}$. This enhancement arises from structure distortions that bring C=O groups into closer proximity and orient them toward the center of the G-quartet plane, thereby reducing inter-chromophore distances and strengthening their coupling (Figure \ref{fig:layer}b). However, this distortion compromises the geometric requirements for Hoogsteen hydrogen bonding, as the N1-H$\cdot\cdot\cdot$O6 distances and angles deviate from those necessary for stable hydrogen bond formation.  

\subsection{Vibrational Delocalization and Molecular Origins of IR Spectra in G-Quadruplexes}
Using the average site frequencies and coupling constants obtained from MD simulations, we construct the average Hamiltonian, $\kappa$, for G3-G5. Diagonalization of $\kappa$ yields the normal modes, their associated frequencies, and transition dipole moments (Eq. \ref{eq:TD}), whose squared magnitudes determine the IR intensities of the modes. As shown in Figure S7, the regular and symmetric arrangement of guanine residues promotes strong vibrational coupling among the C=O chromophores, leading to the emergence of two dominant normal modes in each G-quadruplex. These modes are nearly degenerate within each system, and their frequencies closely match the peak positions in the calculated IR absorption spectra. The inverse participation ratios of these dominant modes are approximately 9 across G3, G4 and G5, indicating substantial vibrational delocalization. Each mode therefore arises from the collective motion of $\sim$9 C=O oscillators and extends across multiple stacked G-quartets.

\begin{figure}
	\centering
	\includegraphics[width=0.35\textwidth]{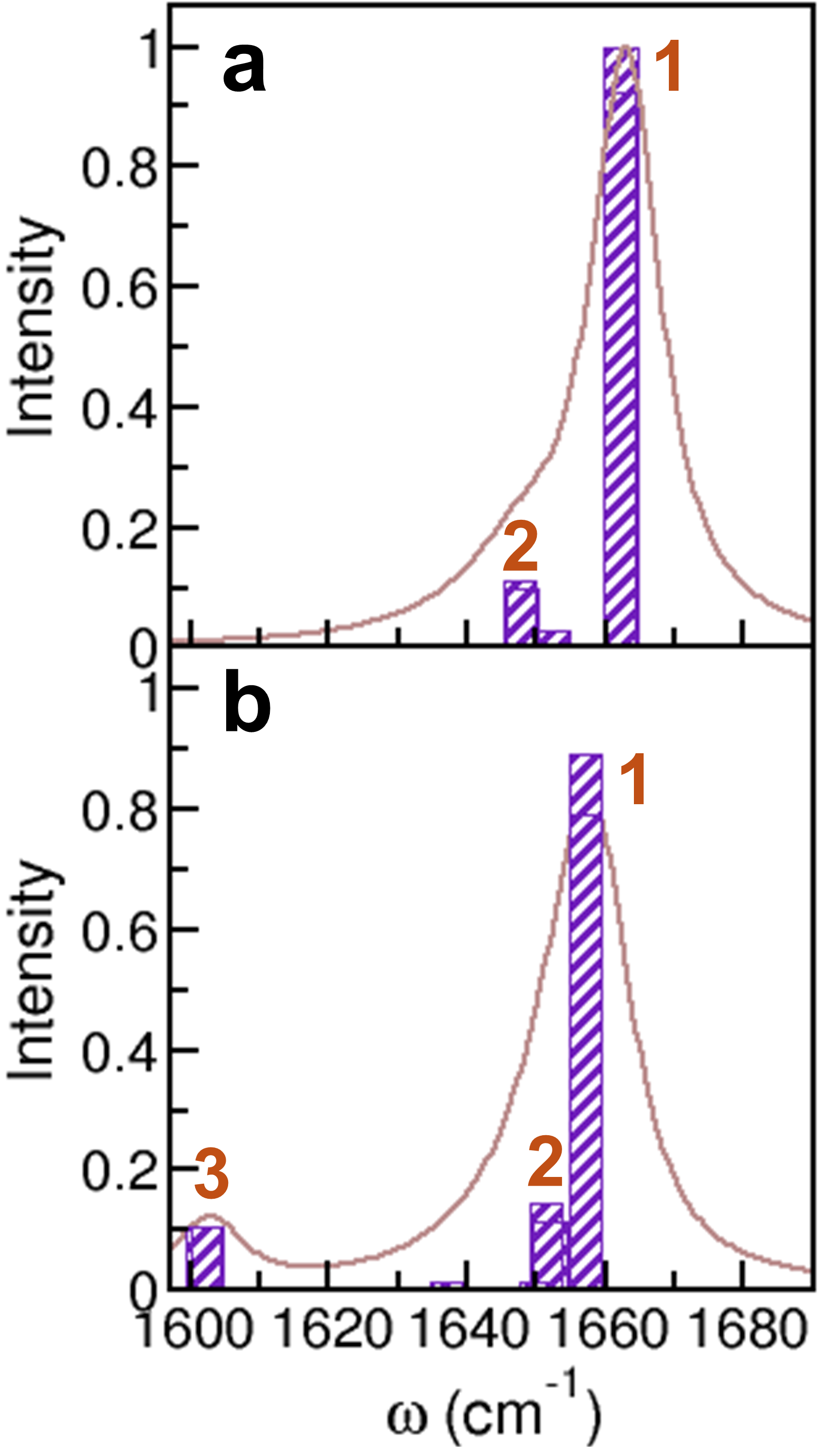}
	\caption{Comparison of vibrational normal modes (indigo bars) and IR absorption spectra (brown lines) of (a) unlabeled and (b) $^{13}$C/$^{15}$N labeled G5. All intensities are normalized to the maximum intensity of the unlabeled system to facilitate direct comparison.}
	\label{fig:normalmodes}
\end{figure}

As shown in Figure \ref{fig:normalmodes}a, for G5 the dominant normal modes are located at 1662.1 and 1662.3 cm$^{-1}$, in excellent agreement with the main IR absorption peak at 1662.8 cm$^{-1}$. This close correspondence validates the use of the average Hamiltonian to elucidate the origin of the calculated IR spectra, despite neglecting dynamical evolution of the C=O site frequencies and couplings due to structural and environmental fluctuations. These modes are delocalized over 8 C=O chromophores, with the predominant contributions coming from residues 3, 8, 13 and 18 in the central Layer 3 of the G-quadruplex (Figure \ref{fig:coup}c). Additional intensity is contributed by coupled C=O motions in Layers 4 and 5, which are covalently connected to residues in Layer 3, reinforcing the collective character of these normal modes. A second spectral feature with appreciable intensity appears at 1647.6 and 1648.0 cm$^{-1}$, arising from coupled C=O vibrations spanning multiple G-quartet layers, particularly Layers 1 and 2. These modes account for the shoulder feature near 1647 cm$^{-1}$ observed in the calculated IR spectrum. 

We then analyze $\kappa$ for G5 in the presence of $^{13}$C/$^{15}$N isotope labeling applied to the central Layer 3. Compared to the unlabeled system, the two dominant normal modes exhibit a red shift to $\sim$1657 cm$^{-1}$, with their principal contributions redistributed to C=O chromophores in Layers 4 and 5. A second set of normal modes appears near 1651 cm$^{-1}$, primarily associated with chromophores in Layers 1 and 2. Given their close spacing in frequency, these modes collectively give rise to the intense IR absorption band at 1657.8 cm$^{-1}$. In addition, a new pair of normal modes with noticeable intensity emerges at 1601.8 and 1602.3 cm$^{-1}$. These modes are highly localized on the $^{13}$C/$^{15}$N labeled residues 3, 8, 13 and 18, in good agreement with the calculated isotope peak at 1602.8 cm$^{-1}$.  

Therefore, G3-G5 constitute well-defined model systems for elucidating the molecular origins of linear and 2D IR spectra of G-quadruplexes. Because all chromophores correspond to guanine C=O groups, their site frequencies show a relatively narrow distribution (1620-1680 cm$^{-1}$), with average values of 1645-1659 cm$^{-1}$ (Figures \ref{fig:freqdist} and S6), which define the spectral window of the linear and 2D IR responses. Moreover, the regular arrangement of guanine residues gives rise to predominantly positive inter-chromophore couplings, which can reach up to 13.5 cm$^{-1}$. These couplings arise from a combination of through-bond and through-space interactions, including stacking and Hoogsteen hydrogen bonding between guanine bases, and  generate delocalized normal modes that are blue-shifted by $\sim$10 cm$^{-1}$ relative to the C=O site frequencies. Consequently, both linear and 2D IR spectra of G3-G5 are dominated by a single spectral feature, although G5 begins to exhibit a shoulder associated with increased structural heterogeneity.

Both C=O site frequencies and vibrational couplings directly encode the underlying G-quadruplex structure. While Hoogsteen hydrogen bonding is preserved in the outer layers of G3-G5, it becomes  progressively disrupted toward the interior, leading to distinct shifts in site frequencies and enhanced inter-chromophore couplings. This structural evolution produces systematically blue-shifted spectral features in the linear and 2D IR spectra with increasing stack size. In particular, G5 exhibits the largest blue shift, which originates from the unique environment of its central Layer 3, where the absence of Hoogsteen hydrogen bonding at the C=O sites elevates their frequencies and strengthens positive couplings. These findings establish a direct link between layer-specific structural heterogeneity and emergent spectroscopic features.

Isotope labeling of Layer 3 in G5 provides further insight into vibrational delocalization. First,  $^{13}$C/$^{15}$N substitution lowers the site frequencies of guanine residues 3, 8, 13 and 18 by 48 cm$^{-1}$, removing them from the dominant normal modes and thereby red-shifting the main IR band. Second, it disrupts collective vibrational motion across the G-quartet stack, resulting in more localized excitations confined to subunits (e.g., Layers 1-2 or 4-5). Finally, the frequency separation of the labeled residues gives rise to a distinct isotope-induced feature, enabling layer-specific spectroscopic resolution. Together, these results demonstrate how structural organization, electrostatic environment and vibrational coupling shape the linear and 2D IR signatures of G-quadruplexes.

\section{Conclusion}
In this work, we combine MD simulations and a mixed quantum/classical framework to predict the linear and 2D IR spectra of three model G-quadruplexes in the 1600-1800 cm$^{-1}$ region. MD simulations reveal that G3, G4 and G5 exhibit overall structural symmetry along the G-quartet stack, accompanied by pronounced layer-dependent heterogeneity. Contrary to the prevailing view of uniformly organized G-quadruplex structures, we find that Hoogsteen hydrogen bonding is maintained in terminal G-quartet layers but progressively weakens toward the core. This effect is most significant in G5, where the central layer undergoes near-complete disruption of Hoogsteen hydrogen bonding. These structural variations give rise to distinct spectroscopic features, and the predicted linear and 2D IR spectra are in good agreement with experimental measurements, with peak positions and linewidths reproduced within 12 cm$^{-1}$. 

Analysis of the vibrational Hamiltonian reveals that the dominant features in the linear and 2D IR spectra originate from normal modes that are delocalized over approximately 9 C=O chromophores spanning multiple G-quartet layers. Structural heterogeneity in G5 results in significant blue shifts in the site frequencies of the guanine C=O stretches and enhanced inter-chromophore couplings in the central Layer 3. To probe these effects, we introduce $^{13}$C/$^{15}$N isotope labels in Layer 3, which lower the site frequencies of the labeled C=O chromophores by 48 cm$^{-1}$ based on DFT calculations. This isotope substitution red-shifts the main spectral feature in both the linear and 2D IR spectra and generates a distinct isotope peak separated from the main band, in good agreement with experiment. These isotope-induced spectral characters arise from the combined effects of reduced site frequencies and disrupted exciton delocalization, effectively partitioning the coupled chromophores and enabling layer-specific spectroscopic resolution.

G-quadruplexes are implicated in a wide range of biological processes, yet their structural heterogeneity, conformational dynamics and mechanisms of action remain incompletely understood.  The combined computational-experimental approach presented in this work provides an effective platform for probing the structure and dynamics of G-quadruplexes in aqueous environments and directly linking molecular-level features to vibrational spectroscopic observables. In particular, systematic comparison of IR line shapes across G-quadruplex stacks reveals size-dependent spectral signatures that reflect underlying structural evolution. The incorporation of $^{13}$C/$^{15}$N isotope labels further enables selective interrogation of individual vibration modes, providing direct insight into inter-chromophore coupling and vibrational delocalization. This approach establishes a general framework for dissecting structure-spectrum relationships in G-quadruplexes and, more broadly, nucleic acids with both canonical and non-canonical architectures. Leveraging the high temporal and spatial resolution of linear and 2D IR spectroscopy, this methodology will facilitate the investigation of structural dynamics and functional mechanisms of nucleic acid assemblies at the molecular level. 

\section{Materials and Methods}

\subsection{MD simulations}
MD simulations of G3, G4 and G5 were performed using the Amber 2020 software package.\cite{Case2020} Initial structures were constructed from experimentally determined G-quadruplex structures (PDB IDs 6A85, 4R44 and 1EMQ),\cite{Liu2018,Mandal2014,Patel1999} and K$^+$ ions were placed in the central channel between adjacent G-quartets. Each system was solvated in a truncated octahedral box of TIP3P water,\cite{jorg+83jcp} additional K$^+$ ions were added to neutralize the overall charge, and the simulation box was adjusted to reproduce an experimental K$^+$ concentration of 40 mM. DNA was modeled using the PARMBSC1 force field,\cite{Ivani2016} and \ce{K+} ions were described using the Joung-Cheatham ion parameters.\cite{Joung2008} Long-range electrostatic interactions were treated using the particle mesh Ewald method,\cite{Essmann1995,Darden1993} and bonds involving hydrogen atoms were constrained using the SHAKE algorithm. \cite{Ryckaert1977} Following energy minimization and equilibration, 2 ns production simulations were carried out in the NPT ensemble at 298 K and 1 atm using a 2 fs integration time step. Configurations were saved every 10 fs for subsequent spectra calculations. 

Heavy-atom RMSDs and hydrogen bond occupancies were calculated using the {\it cpptraj} module of the AMBER 2020 package.\cite{Roe2013} Hydrogen bond analysis focused on  guanine O6 atoms because the C6=O6 stretching mode serves as the chromophore of interest in this work. Additional details of system construction, simulation protocols and structural analyses are provided in the Supporting Information.

\subsection{DFT calculations}

DFT calculations were performed on 9-methylguanine (mG) in the gas phase to determine the $^{13}$C/$^{15}$N isotope shift of the guanine C=O stretching mode using the Gaussian 16 program.\cite{g16} To mimic the experimental condition in \ce{D2O}, all labile H atoms in mG were replaced by deuterium. For the isotope labeled system, all C and N atoms in mG were substituted with their $^{13}$C and $^{15}$N isotopes, respectively. The electronic structure was described using the B3LYP density functional,\cite{beck93jcp} D3 dispersion correction\cite{grim+10jcp} and the 6-311G(d,p) basis set. Following geometry optimization, we performed harmonic frequency analysis to obtain the vibrational frequencies in both unlabeled and $^{13}$C/$^{15}$N labeled mG. A scale factor of 0.9679 was applied to the computed frequencies to correct for systematic errors arising from vibrational anharmonicity and the inaccuracy of the electronic structure model.\cite{Andersson2005} The resulting frequencies for mG and $^{13}$C/$^{15}$N-labeled mG are 1746.2 and 1697.9 cm$^{-1}$, respectively, yielding an isotope-induced frequency shift of 48.3 cm$^{-1}$.

\subsection{IR spectra calculations}
The IR absorption spectra of G3, G4 and G5 were calculated using a mixed quantum/classical treatment of the line shape theory.\cite{McQuarrie2000,Mukamel1995,Auer2008,Jiang2019} Within this framework, a vibrational subspace comprising all guanine C=O stretching modes is treated quantum mechanically, while higher frequency vibrational modes are neglected and the remaining nuclear degrees of freedom are represented as a classical bath sampled from MD simulations. The IR absorption line shape is given by\cite{Mukamel1995,Auer2008,Jiang2019}
\begin{equation}
I(\omega)\sim Re\int_{0}^{\infty}dt e^{-i{\omega}t}\sum_{ij}\langle m_i(0)F_{ij}(t)m_j(t)\rangle e^{-t/2T_1},
\label{eq:IR}
\end{equation}
where $i$ and $j$ index the guanine C=O chromophores, $m_i$ is the projection of the transition dipole moment onto the polarization direction of the incident IR light, $F(t)$ is the exciton time-evolution matrix, and $T_1$ is the vibrational lifetime of the first excited state, which is taken to be 649 fs.\cite{Jiang2019} 

The time-dependent vibrational Hamiltonian is
\begin{equation}
\kappa_{ij}(t)=\omega_i(t)\delta_{ij}+\omega_{ij}(t)(1-\delta_{ij}),
\label{eq:Hamil}
\end{equation}
where $\omega_i$ is the site frequency of chromophore $i$ and $\omega_{ij}$ is the excitonic coupling between chromophores $i$ and $j$. The site frequencies were determined using the GT$_2$U$_2$ vibrational frequency map,\cite{Jiang2019} while the coupling constants were calculated using the TCC model.\cite{Jiang2020} Details of the transition dipole model, numerical propagation of the exciton Hamiltonian and electric field calculations are provided in the Supporting Information.

The GT$_2$U$_2$ frequency map expresses $\omega_i$ as a linear function of the local electric field surrounding the C=O chromophore,\cite{Jiang2019}
\begin{equation}
  \omega_i = \omega_0 + \sum_{k\alpha} c_{k\alpha}E_{k\alpha}, 
   \label{eq:freqmap}
\end{equation}
where $\omega_0$ is the reference frequency in a non-polar solvation environment, $E_{k\alpha}$ denotes the electric field component acting on atoms C6, O6 and N1, and $c_{k\alpha}$ are the corresponding combination coefficients.\cite{Jiang2019} To quantify the microscopic origin of the frequency shifts, the average site frequency shift relative to $\omega_0$ was decomposed as
\begin{equation}
\Delta\langle\omega_i\rangle\equiv\langle\omega_i\rangle-\omega_0=\sum_{k\alpha} c_{k\alpha} 
\left(
E^{\mathrm{Coord~K^+}}_{k\alpha} +
E^{\mathrm{In-plane}}_{k\alpha} +
E^{\mathrm{Stacking}}_{k\alpha} +
E^{\mathrm{Solution}}_{k\alpha}
\right),
\label{eq:decomp}
\end{equation}
where the average total electric field was partitioned into contributions from coordinated K$^+$ ions, guanine residues in the same G-quartet plane as the C=O chromophore, residues in adjacent stacked layers, and the surrounding solvent and ionic environment. Each contribution was obtained by evaluating the corresponding components of the average electric field from the MD trajectories while excluding all other terms. 

\subsection{2D IR spectra calculations}
Based on the 2 ns MD simulations, 2D IR spectra of G3, G4, G5 and $^{13}$C/$^{15}$N-labeled G5 were computed under parallel pump-probe polarization conditions using the NISE package (version 3.4).\cite{jansen2006,jansen2009,jansen2010,jansen2012,jansen2013,jansen2023} The ground-state Hamiltonian and transition dipole trajectories were generated using the same procedure as for the linear IR calculations. To improve computational efficiency, coupling constants with magnitudes smaller than 0.001 cm$^{-1}$ were neglected. An anharmonicity of 14 cm$^{-1}$ was used, consistent with experimental 2D IR measurements of dGMP in D$_2$O.\cite{Krummel2003} The pump-probe waiting time was set to 0. The final 2D IR spectra were obtained by averaging over 1990 uniformly spaced time origins along the MD trajectories. 

\subsection{Normal mode analysis}
The average vibrational Hamiltonian, $\kappa$, was obtained by averaging the instantaneous Hamiltonian of G3, G4 and G5 over the MD trajectories. Diagonalization of $\kappa$ yielded the normal mode frequencies and eigenvectors. The transition dipole moment of the $n^{th}$ normal mode was calculated as 
\begin{equation}
    \vec{M}_n=\sum_j U_{jn}\vec{m}_j,
    \label{eq:TD}
\end{equation}
where $U_{jn}$ is the eigenvector coefficient of chromophore $j$ in normal mode $n$, and $\vec{m}_j$ is the corresponding local transition dipole moment. The IR intensity of each normal mode is proportional to $|\vec{M}_n|^2$. 

The extent of vibrational delocalization was quantified using the inverse participation ratio\cite{Cho1994,Baiz2013}
\begin{equation}
    R_n=\left[\sum_j(U_{jn})^4 \right] ^{-1},
\end{equation}
which provides an estimate of the effective number of C=O chromophores participating in the $n^{th}$ normal mode. Larger $R_n$ values indicate greater vibrational delocalization.

\subsection{Sample preparation}
Unlabeled d(TG$_3$T), d(TG$_4$T), and d(TG$_5$T) oligonucleotides were purchased from IDT (Coralville, IA). Labeled d(TG$_5$T) was synthesized using standard methods and 2$^\prime$-deoxyguanosine phosphoramidite ($^{13}$C$_{10}$, 98\%; $^{15}$N$_5$, 98\%; Cambridge Isotope Laboratories, Andover, MA) for the labeled position, and purified by reversed-phase HPLC.\cite{Price2020} Commercially-obtained oligonucleotides were disaggregated by dissolving them in 0.1 M LiOH, heating to 95 $^\circ$C for 5 minutes, and cooling slowly to room temperature.\cite{Price2020,Bardin2008} After cooling, disaggregated oligonucleotides were dialyzed against 0.1 M LiCl for 3 hours and against deionized \ce{H2O} (3 h) three times. All purified and disaggregated oligonucleotides were dried by lyophilization and redissolved in 40 mM Tris in \ce{D2O} (pD 7.2) to a monomer concentration of 3 mM, left overnight at 4 °C for H/D exchange, and re-lyophilized. For IR spectroscopy, deuterated samples were redissolved in an equivalent volume of \ce{D2O} supplemented with 40 mM KCl, heated for 10 minutes at 90 $^\circ$C, and cooled to room temperature. 

\subsection{Linear and 2D IR spectroscopy}
For spectroscopic analysis, samples were placed between two 2 mM thick \ce{CaF2} windows separated by a 50 $\mu$m PTFE spacer in demountable liquid sample cells. All experiments were performed at room temperature. FTIR spectra were acquired at 2 cm$^{-1}$ resolution using a JASCO 6800 spectrometer equipped with a DLaTGS detector. Buffer backgrounds were subtracted and low-order polynomial baseline correction was applied to the background-corrected spectra. 2D IR spectra were collected using a PhaseTech Spectroscopy (Madison, WI) 2DQuick Array spectrometer, as described previously,\cite{Price2020,Price2022} at a pump-probe delay of 0 ps using 4-frame phase cycling and parallel pump and probe polarizations. Raw 2D IR data were averaged, background corrected, and apodized using a Hamming window prior to Fourier transform. For unlabeled G-quadruplexes, spectra were calibrated using the observed frequencies in associated FTIR spectra. For isotope-labeled d(TG$_5$T) complexes, frequencies were calibrated using an external standard (2-hydroxy-5-nitrobenzaldehyde).  

\begin{acknowledgement}
L.W. thanks Professor Wilma Olson for helpful discussions about the structural characterization of G-quadruplexes. L.W. acknowledges the support from the National Institutes of Health through the Award R01GM130697. W.M., S.L. and L.W. thank the Office of Advanced Research Computing at Rutgers University for providing access to the Amarel server. S.D.M thanks professor Jonathan K. Watts of the University of Massachusetts Chan Medical School for preparing the isotope-labeled d(TG$_5$T) oligonucleotide. S.D.M. acknowledges support from the National Institutes of Health through award R15GM151692. 
\end{acknowledgement}

\begin{suppinfo}
Details of MD simulations and vibrational spectral modeling; experimental linear and 2D IR spectra; convergence tests of the electric field cutoff in vibrational frequency calculations; structural characterization and vibrational Hamiltonian analysis of G3-G5
\end{suppinfo}

\bibliography{G-quadruplex}

\end{document}